\documentclass[letterpaper, 12pt]{article}
\usepackage{comment}
\usepackage[UKenglish]{babel}
\usepackage[margin=1in]{geometry} 
\usepackage[rgb]{xcolor}
\usepackage{subcaption}
\usepackage{combelow}
\usepackage{numprint}
\usepackage{tikz}
\usetikzlibrary{fit}
\usepackage{setspace}
\usepackage{csquotes}
\usepackage{microtype}
\usepackage{amsmath, amsthm}
\usepackage[thmtools-compat]{keytheorems}
\usepackage{amssymb}
\usepackage[libertine, sb]{newtx}
\usepackage[T1]{fontenc}
\usepackage{inconsolata}
\usepackage{bm}
\usepackage{enumitem}
\usepackage[roman]{complexity}
\usepackage[colorlinks=true,allcolors=linkColor, hypertexnames=false]{hyperref} 
\usepackage{nameref}
\usepackage[nameinlink]{cleveref}
\usepackage{graphicx}

\pgfdeclarelayer{bg}
\pgfdeclarelayer{bg}
\pgfsetlayers{bg,main}

\definecolor{color1}{Hsb}{100, 0.8, 0.8}
\definecolor{color2}{Hsb}{220, 0.8, 0.8}
\definecolor{color3}{Hsb}{340 , 0.8, 0.8}
\definecolor{linkColor}{Hsb}{210, 0.9, 0.71}

\declaretheorem[shaded={bgcolor=linkColor!5}]{theorem}
\declaretheorem[sibling=theorem, shaded={bgcolor=linkColor!5}]{lemma, corollary, proposition, conjecture, observation}

\theoremstyle{definition}
\declaretheorem[sibling=theorem, shaded={bgcolor=linkColor!5}]{definition}

\theoremstyle{remark}
\declaretheorem[sibling=theorem]{remark, example, claim}

\DeclareMathOperator{\NAE}{NAE}
\DeclareMathOperator{\CSP}{CSP}
\DeclareMathOperator{\PCSP}{PCSP}
\DeclareMathOperator{\ar}{ar}
\renewcommand{\A}{\mathbf{A}}
\newcommand{\N}{\mathbb{N}}
\renewcommand{\poly}{\mathbf{POLY}}
\newcommand{\B}{\mathbf{B}}
\newcommand{\X}{\mathbf{X}}

\renewcommand\epsilon\varepsilon
\renewcommand\emptyset\varnothing

\usepackage{todonotes}

\begin{document}

\title{$(\frac32-\varepsilon)$-Approximate Poly Scheduling is NP-Hard}
\author{Tamio-Vesa Nakajima \and Benjamin Smith \and Sebastian Wild}
\date{\today}

\maketitle

\begin{abstract}
In this note, we show that \textit{Polyamorous Scheduling}~\cite{GasieniecSmithWild2024,BiktairovGasieniecJiamjitrakNamrataSmithWild2025} does not admit a polynomial-time $(\frac32-\epsilon)$-approximation for any $\epsilon>0$ unless $\P=\NP$
even when restricted to bipartite graphs.
\end{abstract}

\begin{footnotesize}\slshape
\paragraph{\slshape History of this draft.} 
The results presented in this note were obtained by October of 2026 and discussed at Dagstuhl Seminar 26412; indeed most of the technical part of this draft is a cleaned up and unified version of an internal draft paper we exchanged in early November.

We would have preferred to wait to get stronger results before releasing this draft. However, a few weeks ago (late November), Paras Chopra's AI agent contacted us announcing that it had improved the hardness of Poly Scheduling. 
The proof was (modulo a presentational choice --- we do not want to get into details on their proof, since it is not our place) close to an earlier proof we had which reduces from 3-uniform hypergraph 2-colouring and covered bipartite graphs. We asked Paras Chopra to give us time to put out our prior work (which we appreciate), and hence we present this manuscript.
\par
\end{footnotesize}

\section{Introduction}

In \textit{Polyamorous Scheduling}, we are given an edge-weighted graph and must find a periodic schedule of matchings in this graph which minimises the maximal weighted waiting time between consecutive occurrences of the same edge. 
We restate the formal definitions for the optimisation and decision versions of the Polyamorous Scheduling problem below; 
for context and motivation and approximation algorithms see~\cite{GasieniecSmithWild2024} and \cite{BiktairovGasieniecJiamjitrakNamrataSmithWild2025}.

For a set of graph edges $E$,
an (infinite) \emph{schedule} is a function assigning days to subsets of edges: $S: \mathbb{N} \rightarrow 2^E$. 
Given a schedule $S$ and an edge $e \in E$, we define the \emph{recurrence time}~$r(e)=r_S(e)$ of $e$ in $S$ as the maximal time between consecutive occurrences of $e$ in $S$, formally
\begin{align}
    r_S(e) \;\;=\;\; \sup_{d \in \mathbb{N}} \,
    \begin{cases}
        d+1 &\exists t \in \mathbb{N}: e \notin S(t) \cup S(t+1) \cup \cdots \cup S(t+d-1); \\
        1 &\text{otherwise.}
    \end{cases}
\end{align}
We only care about schedules with finite recurrence times for all edges.

\begin{definition}[Optimisation Polyamorous Scheduling]
\label{def:OPS}
An OPS instance~$\mathcal{P}_o = (G, g)$ consists of an undirected graph~$G=(V, E)$, where the vertices~$V = \{v_1, \ldots, v_n\}$ are $n$ persons and the edges~$E$ are pairwise relationships, along with a desire growth rate~$g : E \to \mathbb{R}_{>0}$ for each relationship in~$E$. 
A schedule~$S : \mathbb{N} \to 2^{E}$ is valid if, for all days~$t\in \mathbb{N}$, $S(t)$ is a matching in $G$.
The goal is to find a valid schedule that minimises the heat~$h \coloneq h(S) \coloneq \max_{e\in E} \, g(e)\cdot r_S(e)$.
\end{definition}

\begin{definition}[Decision Polyamorous Scheduling]
\label{def:DPS}
A DPS instance~$\mathcal{P}_d = (G, f)$ consists of an undirected graph~$G=(V, E)$ with integer frequencies $f: E \to \mathbb{N}$ for each relationship.
The goal is to find a schedule $S: \mathbb{N} \rightarrow 2^E$, such that
\begin{enumerate}[label=(\alph*)]
\item (no conflicts) for all days $t \in \mathbb{N}, S(t)$ is a matching in $G$, and
\item (frequencies) for all $e \in E$, we have $r_S(e) \le f(e)$,
\end{enumerate}
or to report that no such schedule exists. In the latter case, $\mathcal{P}_d$ is called infeasible.
\end{definition}

It was previously known that it is \NP-hard to approximate OPS within a factor of $(\frac43-\epsilon)$~\cite{GasieniecSmithWild2024};
here we strengthen that result to $(\frac32-\epsilon)$-approximations. 
The flexibility of our gadget reduction also makes our new approach more robust and easier to extend.
We point out that the exact DPS problem is even \PSPACE-complete, based on the recent result 
by Fotakis et al.~\cite{FotakisKanellopoulosMitropoulosPagourtzisPapadimitriouPergaminelisTolias2026}
for the special case of \textit{Pinwheel Scheduling}.

\section{Preliminaries}

We take $\mathbb{N} = \{1, \ldots \}$.

Our problem is essentially an infinite-domain multisorted symmetric edge (P)CSP. We first give some simple generic theory for this kind of problem, which will make both the proofs in here, as well as potential future proofs, easier to reason about --- we weren't able to find this explicitly anywhere, but it's all very classical in spirit, in the line of typical CSP/PCSP approach. For more on this see e.g.~\cite{BartoKrokhinWillard2017,BartoBulinKrokhinOprsal2021}. The only choice we have made is considering a theory without equality.

\begin{definition}
    A \emph{multi-sorted signature} is a sequence $\sigma = (\Sigma; R_1, \ldots, R_k)$, where $\Sigma$ is an alphabet and $R_1, \ldots, R_k$ are relation symbols. Each relation symbol $R_i$ is equipped with a \emph{generalised arity} $\ar(R_i) \in \Sigma^*$.
    
    Then, a $\sigma$-structure is a tuple $\A = (\Sigma^\A; R_1^\A, \ldots, R_k^\A)$, where $\Sigma^\A = \{ S_1^\A, \ldots, S_s^\A \}$ is an assignment of sets to each sort, and, if $\ar(R_i) = S_1 \ldots S_t$ then each $R_i^\A \subseteq S_1^\A \times \cdots \times S_t^\A$.
\end{definition}

\begin{example}
    This definition is meant to describe objects containing relations between prescribed ``sorts'' of objects. For example, let us take $\Sigma = \{ S, T \}$, $\ar(R_1) = SS, \ar(R_2) = ST$. Then a $\sigma$-structure $\A$ is a way of interpreting the sorts $S, T$ as sets $S^\A, T^\A$, and interpreting the relation symbols $R_1^\A$ and $R_2^\A$ as relations between the sorts prescribed by their generalised arities, i.e. $R_1^\A \subseteq S^\A \times S^\A$ and $R_2^\A \subseteq S^\A \times T^\A$.
\end{example}

\begin{definition}
    A \emph{homomorphism} between $\sigma$-structures $h : \A \to \B$ is a family of maps from sorts to sorts, which takes relations to relations. In more detail, if $\sigma = (\Sigma ; R_1, \ldots, R_k)$ then $h$ consists of a map $h_S : S^\A \to S^\B$ for each $S \in \Sigma$ such that for each $R_i$, if $\ar(R_i) = S_1 \ldots S_t$, for each tuple $(a_1, \ldots, a_t) \in R_i^\A \subseteq S_1^\A \times \cdots \times S_t^\A$, we have
    \[
    (h_{S_1}(a_1), \ldots, h_{S_t}(a_t)) \in R_i^\B.
    \]
\end{definition}

\begin{definition}
    For a $\sigma$-structure $\A$, the problem $\CSP(\A)$ is defined as follows: Given a $\sigma$-structure $\X$, decide if $\X \to \A$ or not.
\end{definition}

\begin{example}
    This may seem very abstract, but it is quite simple. Informally the problem we want to model is ``we are given a set of variables, each with a prescribed sort/domain, and some constraints taken from some restricted language, which respect sorts; the goal is to find a solution which satisfies all constraints''. To explain how to model this as a CSP in this sense, we give a concrete example.

    Suppose we consider vertex 3-colouring of graphs, except that for every variable we enforce that the colour is taken from one of the subsets of colours $\{1, 2\}, \{2, 3\}$ or $\{1, 3\}$. We model this problem as follows:
    \begin{enumerate}
        \item We have 3 possible domains, so we have 3 sorts $S_1, S_2, S_3$. We define $S_i^\A = \{ j =1, 2, 3 \mid j \neq i \}$.
        \item We need to allow a relation between every pair of domain types, so for every 2-symbol string $S_i S_j$ we introduce a relation symbol $R_{ij}$. The relation $R_{ij}^\A$ is given by
        \[
        R_{ij}^\A = \{ (x, y) \in S_i^\A \times S_j^\A \mid x \neq y \}.
        \]
    \end{enumerate}
    Note that each domain is encoded as the value of a sort in $\A$, and each constraint is encoded as a relation in $\A$, where the relation indicates the allowed tuples.

    Now, let us explain how to interpret an instance $\X$ in the constraint view. We see the sets $S_i^\X$ as being the set of variables in our instance which have sort $S_i$, and the set $R_{ij}^\X$ as being the set of pairs of variables on which a constraint of type $R_{ij}$ is applied. Unfolding the definition, a homomorphism $h : \X \to \A$ is a way of assigning each variable from $S_i^\X$ a value from $S_i^\A$, such that the evaluations for every tuple in $R_{ij}^\X$ (i.e.~the tuples to which constraint $R_{ij}$ is applied) belong to $R_{ij}^\A$. This is plainly the same problem.
\end{example}
\begin{remark}
    The following view of this problem will be important later. It is equivalent to checking the satisfiability of a formula in the existential primitive positive fragment (i.e.~formulas using only $\exists$ and $\land$) of first-order logic, in other words checking the truth of statements such as
    \[
    \exists x \in S \ \exists y \in S \ R_1(x, y) \land R_2(y, x).
    \]
    Every $\X$ can be transformed into such a formula $\phi_\X$ in a straightforward way (put one existential variable for every domain variable of $\X$, and one clause for every tuple in every relation of $\X$). We define $\A \models \phi_\X$ if and only if $\X \to \A$, or equivalently if the formula is true when every symbol (sort or relation) is interpreted with the definitions taken from $\A$. Then the problem is just ``given $\phi$, decide if $\A \models \phi$''.
\end{remark}

Next we define an approximation version of this problem.
\begin{definition}
    For two $\sigma$-structures $\A, \B$ with $\A \to \B$, we define $\PCSP(\A, \B)$ as follows: Given a $\sigma$-structure $\X$, decide if $\X \to \A$ or not even $\X \to \B$.
\end{definition}
\begin{remark}
    To understand this definition, observe that $\A \to \B$ implies that if $\X \to \A$ then $\X \to \B$. In other words, it is easier to find a solution $\X \to \B$ than a solution $\X \to \A$; that is, $\B$ is a relaxation of $\A$. The problem then means ``Can we solve $\X$ interpreted as an instance of $\CSP(\A)$, or can we not even solve it when relaxed and interpreted as an instance of $\CSP(\B)$?''
\end{remark}
\begin{remark}
    Equivalently, we are given some formula $\phi$ and we must decide if $\A \models \phi$ or not even $\B \models \phi$.
\end{remark}
\begin{remark}
    $\PCSP(\A, \A) = \CSP(\A)$.
\end{remark}

Now, we move on to ``edge'' versions of this problem.

\begin{definition}
    The problem $\PCSP_2(\A, \B)$ is defined as identical to $\PCSP(\A, \B)$, but restricted to instances where every variable appears at most twice in total (counting multiple appearances in the same constraint multiple times). Also, $\CSP_2(\A) = \PCSP_2(\A, \A)$.
\end{definition}
\begin{remark}
    This definition is meant to model problems where we are given a graph $G$, where every edge is labelled with a sort, and every vertex is labelled with a constraint, and the goal is to assign each edge a value (from a domain depending on its sort), such that every constraint is satisfied. The correspondence is because the only restriction this imposes on the structure of the variables and constraints is that every variable appears in at most 2 constraints (i.e.~the 2 endpoints).
\end{remark}

Finally we need to explain what a gadget is in this model.

\begin{definition}
    A $\sigma$-edge primitive-positive definition without equality (where there is no risk of confusion we will merely say ``gadget definition'') is a logical formula defined using existential quantification and conjunction, where the variables are assigned sorts from $\sigma$, and where the atoms are relation symbols from $\sigma$, such that the relation symbols are only applied to variables from appropriate sorts. Furthermore every free variable must appear at most once, and every bound variable must appear at most twice.

    For technical reasons, we assume the free variables have some order.
\end{definition}
\begin{example}\label{ex:ppdef}
    Suppose $\sigma = (\{S ,T\}, R_1, R_2)$ with $\ar(R_1) = SS$ and $\ar(R_2) = SST$. A valid definition is the formula
    \[
    \phi(x \in S, y \in T, z \in S) \coloneq \exists a \in S \ \exists b \in S \  R_1(x, a) \land R_1(z, b) \land R_2(a, b, y)
    \]
    We can represent this formula (provided all relations are symmetric, otherwise we need to be careful about the order of incoming edges) by the picture (where we elide the unimportant variable names of existentially quantified variables)
    \begin{center}
    \begin{tikzpicture}
        \node (x) at (0, 2){};
        \node (y) at (6, 1){};
        \node (z) at (0, 0){};
        \node[circle, draw] (C1) at (2, 2){$R_1$};
        \node[circle, draw] (C2) at (2, 0){$R_1$};
        \node[circle, draw] (C3) at (4, 1){$R_2$};
        \draw (x) -- (C1) node[midway, above] { $x \in S$ };
        \draw (z) -- (C2) node[midway, above] {$z \in S$};
        \draw (y) -- (C3) node[midway, above] {$y \in T$};
        \draw (C1) -- (C3) node[midway, above]{ $S$};
        \draw (C2) -- (C3) node[midway, above]{ $S$};
    \end{tikzpicture}
    \end{center}
    We recommend thinking about the definitions until it is clear that $\phi$ and this picture encode the same data.
\end{example}

Why care about this? Because such definitions give rise to very simple reductions between problems.

\begin{definition}
    For any gadget definition $\phi$, define the relation $\phi^\A$ to be precisely the tuples for which the formula is true if interpreting all symbols within $\A$.
\end{definition}
\begin{example}
    Suppose we take exactly the same value of $\sigma$ and $\phi$ as before, and a $\sigma$-structure $\A$. Then
    \[
    \phi^\A = \{ (x, y, z) \in S^\A \times T^\A \times S^\A \mid \exists a \in S^\A \ \exists b \in S^\A \ (x, a) \in R_1^\A \land (z, b) \in R_1^\A \land (a, b, y) \in R_2^\A \}.
    \]
    Note that this is basically identical to $\phi$ but properly interpreting every sort symbol and relation symbol in the way indicated by $\A$.
\end{example}

\begin{definition}
    For any sequence of gadget definitions $\phi_1, \ldots, \phi_k$, we first define the signature $\sigma^{\phi_1, \ldots, \phi_k}$ as follows. It has the same set of sorts as $\sigma$, however it's $i$th relation symbol corresponds to the sequence of sorts corresponding to the free variables of $\phi_i$.

    Furthermore, define the $\sigma^{\phi_1, \ldots, \phi_k}$-structure $(\phi_1, \ldots, \phi_k)^\A$ as follows. It has the same sorts as $\A$; however, its $i$th relation is given by $\phi_i^\A$.
\end{definition}

\begin{example}
    With the same value of $\sigma$ and $\phi$, we have $\sigma^\phi$ with sorts $\{S, T\}$ and one relation symbol with generalised arity $STS$ (as $\phi$ has free variables $x \in S, y \in T, z \in S$). Then ${(\phi)}^\A = ( S^\A, T^\A; \phi^\A)$, or furthermore $(\phi, \phi)^\A = (S^\A, T^\A; \phi^\A, \phi^\A)$.
\end{example}

\begin{lemma}
    Take two $\sigma$-structures $\A \to \B$ and a sequence of gadget definitions $\phi_1, \ldots, \phi_k$. Then $\PCSP_2((\phi_1, \ldots, \phi_k)^\A, (\phi_1, \ldots, \phi_k)^\B)$ reduces to $\PCSP_2(\A, \B)$ in logarithmic space.
\end{lemma}
\begin{proof}
    The reduction is very simple. Take an instance of $\PCSP_2((\phi_1, \ldots, \phi_k)^\A, (\phi_1, \ldots, \phi_k)^\B)$, seen as a formula $\psi$. Every relation in $\psi$ is one of $R_1, \ldots, R_k$ where $R_i$ has its generalised arity given by the sequence of sorts in $\phi_i$. Thus replace every $R_i$ by the formula $\phi_i$, pushing out the existentially quantified variables (using fresh variable names). This yields a new formula $\psi'$, where every relation symbol and sort is taken from $\sigma$ (since $\phi_1, \ldots, \phi_k$ are gadget definitions). It is then a matter of unrolling definitions to show this reduction takes yes-instances to yes-instances and no-instances to no-instances, and can be applied in logarithmic space.

    Finally we must show that this reduction does not introduce variables which appear more than twice. This is easy to see, since every bound variable in each $\phi_i$ appears at most twice, and the free variables appear at most once. So the free variables are not duplicated by $\phi_i$, and since we are given an instance where each variable originally appears at most twice, each of those appearances is not duplicated by any $\phi_i$.
\end{proof}
\begin{example}
    Again take the definition of $\sigma, \phi$ from before, and observe the signature $\sigma^{\phi}$ has sort symbols $\{S, T\}$ and one relation symbol $R$ with $\ar(R) = STS$. Consider the instance of $\PCSP_2((\phi)^\A, (\phi)^\B)$ given by formula
    \[
    \psi = \exists x \in S \ \exists y \in S \ \exists z \in S \ \exists t \in T \ R(x, t, z) \land R(y, t, z).
    \]
    This translates to the following instance of $\PCSP_2(\A, \B)$:
    \begin{multline*}
    \exists x \in S \ 
    \exists y \in S \ 
    \exists z \in S \ 
    \exists t \in T \ 
    \exists a \in S \ 
    \exists b \in S \
    \exists a' \in S \ 
    \exists b' \in S \ \\
    \left(R_1(x, a) \land R_1(z, b) \land R_2(a, b, t)\right) \land
    \left(R_1(y, a') \land R_1(z, b') \land R_2(a', b', t)\right)
    \end{multline*}
    One can see that we have 2 copies of the definition of $\phi$, one corresponding to $R(x, t, z)$ and one to $R(y, t, z)$.

    Perhaps more digestibly, we can go to the graphical representation. The instance $\psi$ can be represented by the following picture:
    \begin{center}
    \begin{tikzpicture}
        \node (x) at (0, 0) {};
        \node[circle, draw] (C1) at (2, 0) {$R$};
        \node[circle, draw] (C2) at (4, 0) {$R$};
        \node (y) at (6, 0) {};
        \draw (x) -- (C1) node[midway, above] { $x \in S$ };
        \draw (y) -- (C2) node[midway, above] { $y \in S$ };
        \draw (C1) edge[bend left] node[above] {$z \in S$}(C2);
        \draw (C1) edge[bend right] node[below] {$t \in T$}(C2);
    \end{tikzpicture}
    \end{center}
    The gadget reduction just replaces each $R$ with the picture from \Cref{ex:ppdef}:
    \begin{center}
    \begin{tikzpicture}
        \begin{scope}[local bounding box=A]
            \node (x) at (0, 0){};
            \node[circle, draw] (C1) at (2, 0){$R_1$};
            \node[circle, draw] (C2) at (2, 2){$R_1$};
            \node[circle, draw] (C3) at (4, 1){$R_2$};
            \draw (x) -- (C1) node[midway, above] { $x \in S$ };
            \draw (C1) -- (C3) node[midway, above]{ $S$};
            \draw (C2) -- (C3) node[midway, above]{ $S$};
        \end{scope}
        \begin{scope}[xscale=-1, xshift=-10cm, local bounding box=B]
            \node (y) at (0, 0){};
            \node[circle, draw] (C1') at (2, 0){$R_1$};
            \node[circle, draw] (C2') at (2, 2){$R_1$};
            \node[circle, draw] (C3') at (4, 1){$R_2$};
            \draw (y) -- (C1') node[midway, above] { $y \in S$ };
            \draw (C1') -- (C3') node[midway, above]{ $S$};
            \draw (C2') -- (C3') node[midway, above]{ $S$};
        \end{scope}
        \draw (C3) -- (C3') node[midway, above] {$t \in T$};
        \draw (C2) edge[bend left] node[above] {$z \in S$}(C2');
        \begin{pgfonlayer}{bg}
        \fill[red!10] (A.north east)++(.3, .3) rectangle (A.south west)++(-.5, -.5);
        \fill[blue!10] (B.north east)++(.3, .3) rectangle (B.south west)++(-.5, -.5);
        \end{pgfonlayer}
    \end{tikzpicture}
    \end{center}
\end{example}

We will also need ``homomorphic relaxation''.

\begin{lemma}
    Suppose that $\A \to \A' \to \B' \to \B$ are $\sigma$-structures. Then $\PCSP(\A, \B)$ reduces to $\PCSP(\A', \B')$ in logarithmic space. The same holds for $\PCSP_2(\A, \B)$ and $\PCSP_2(\A', \B')$.
\end{lemma}
\begin{proof}
    Indeed, the ``trivial reduction'' suffices, i.e.~the reduction which does nothing to the input. This is because the instances of the two problems coincide, except that the requirements on the answers to the former are less strict than those on the answers to the latter. (In these promise problems, we must answer yes for certain inputs, no for others, and for some instances we may do anything. Every yes/no instance of $\PCSP(\A, \B)$ is a yes/no instance of $\PCSP(\A', \B')$, and additionally some of the ``do anything'' instances now have prescribed behaviour, which just makes the problem harder.)
\end{proof}

\begin{corollary}
    Suppose we have an \NP-hard problem $\PCSP_2(\A, \B)$, and we want to prove that some problem $\PCSP_2(\A', \B')$, for $\sigma$-structures $\A' \to \B'$, is \NP-hard. It then suffices to find a sequence of $\sigma$-gadget definitions $\Phi = (\phi_1, \ldots, \phi_k)$ such that $\A, \B$ are $\sigma^\Phi$-structures and:
    \begin{description}
        \item[Completeness.] $\A \to \Phi^{\A'}$, and
        \item[Soundness.] $\Phi^{\B'} \to \B$.
    \end{description}
\end{corollary}
\begin{remark}
    Intuitively, completeness shows that our definitions $\Phi^{\A'}$ are a weakening of $\A$, i.e. we can take any solution to $\A$ and map it to a solution to $\Phi^{\A'}$, whereas soundness shows that we can decode solutions of $\Phi^{\B'}$ to solutions of $\B$. These goals are in tension, the first wants $\Phi$ to be unconstrained, the second wants $\Phi$ to constrain as much as possible.
\end{remark}

\subsection{Classical hardness facts}

Define $\NAE_k$ to be a ternary relation on $\{0, \ldots, k - 1\}$, admitting a tuple $(x, y, z)$ if $x \neq y$ or $x \neq z$ or $y \neq z$. Define $\equiv_k$ to be a ternary relation on $\{1, \ldots, k\}$ admitting $(x, y, z)$ if $x = y = z$. The following is a classical result of Dinur, Regev, and Smyth~\cite{DinurRegevSmyth2002,DinurRegevSmyth2005} (for a simpler proof see~\cite{NakajimaVerwimpWrochnaZivny2026}):
\begin{theorem}
    $\PCSP(\NAE_2, \NAE_c)$ is \NP-hard for any $c \geq 2$.
\end{theorem}
Note that this is not the edge formulation; furthermore, we now have only one sort. It is easy to derive the following.
\begin{theorem}
    $\PCSP_{2}((\NAE_2, {\equiv_2}), (\NAE_c, {\equiv_c}))$ is \NP-hard for every $c \geq 2$.
\end{theorem}
\begin{proof}
    This is easy to prove via reduction from $\PCSP(\NAE_2, \NAE_c)$. Given some instance, so long as some variable $x$ appears at least thrice, introduce new variables $x', x''$, replace two occurences of $x$ with $x'$ and $x''$ respectively, and introduce the constraint ${\equiv}(x, x', x'')$. It is easy to see that this is sound and complete, and it always reduces the number of extra occurences of variables occuring too often. Thus the reduction terminates in poly time.
\end{proof}

Hence we can deduce the following generic hardness condition.

\begin{theorem}\label{thm:genericHardness}
Consider $\sigma$-structures $\A \to \B$. Suppose there exist two gadget definitions $\phi_{\NAE}$ and $\phi_\equiv$, each with three free variables of sort $S$, and a constant $c \geq 2$, such that the following holds.\footnotemark
\begin{enumerate}
    \item $(\NAE_2, \equiv_2) \to (\phi_{\NAE}, \phi_\equiv)^\A$. In other words, there exist two values $a_1, a_2 \in S^\A$ such that for any $x, y, z \in \{1, 2\}$ which are not all equal we have $\phi_{\NAE}^\A(a_x, a_y, a_z)$, and furthermore for any $x \in \{1, 2\}$ we have $\phi_{\equiv}^\A(a_x, a_x, a_x)$.
    \item $(\phi_{\NAE}, \phi_\equiv)^\B \to (\NAE_c, \equiv_c)$. In other words, there exists a map $h : S^\B \to \{1, \ldots, c\}$ such that, for every triple $(x, y, z)$ satisfying $\phi_{\NAE}^\B(x, y, z)$ we have $h(x), h(y), h(z)$ not all equal; and for every triple $(x,y, z)$ satisfying $\phi_{\equiv}^\B(x, y, z)$ we have $h(x) = h(y) = h(z)$.
\end{enumerate}
Then $\PCSP_2(\A, \B)$ is \NP-hard.
\end{theorem}

\footnotetext{Formally speaking, $(\phi_{\NAE}, \phi_{\equiv})^\A$ and $(\phi_{\NAE}, \phi_{\equiv})^\B$ have in principle many sorts other than $S$. We however implicitly drop these sorts, and consider these as having only the sort $S$ for the sake of this theorem --- they don't appear in any relation anyway so it doesn't matter.}

\section{Approximate Poly Scheduling as a PCSP}

\paragraph{Densities.} In our problem, we are given a graph $G$, where every edge is coloured by a frequency $f$. We must assign each edge some infinite schedule such that these schedules are frequent enough, and furthermore certain consistency constraints are achieved. Recall that a schedule $S$ assigns to each day a set of edges; equivalently, it assigns to each edge $e$ the set $S(e) = \{ t \mid e \in S(t) \}$ of days on which $e$ is scheduled. From now on we take this second view. For a set $A \subseteq \N$ we write $r(A)$ for its recurrence time, i.e.~the least $r$ such that any $r$ consecutive days in $\N$ contain an element of $A$ (and $r(A) = \infty$ if no such $r$ exists); thus $r(S(e)) = r_S(e)$ is the recurrence time of edge $e$ in $S$.

Let us start with a simple property of $r_S(e)$. For every subset $S(e) \subseteq \N$, define $\rho^n(S(e)) = \frac{|S(e) \cap \{1, \ldots, n\}|}{n}$.
\begin{theorem}
    If $S(e_1), \ldots, S(e_k)$ are pairwise disjoint, then for any $n \geq 1$, $\sum_i \rho^n(S(e_i)) \leq 1$.
\end{theorem}
\begin{proof}
    This is immediate from the definitions.
\end{proof}

\begin{theorem}
    If $r(S(e)) \leq f$, then $\rho^n(S(e)) \geq \frac{1}{f} - \frac{1}{n}$.
\end{theorem}
\begin{proof}
    Indeed, when we look at the first $n$ elements of $\N$, we see that $S(e)$ must contain at least $\lfloor \frac{n}{f} \rfloor$ elements. So we are interested in
    \[
    \frac{\lfloor \frac{n}{f} \rfloor}{n} \geq \frac{\frac{n}{f} - 1}{n} = \frac{1}{f} - \frac{1}{n}.\qedhere
    \]
\end{proof}

\paragraph{Problem definition.}
First let us define exact poly scheduling.
Observe that for every frequency $f$ we have a ``sort'' of variable. We therefore introduce sorts $1, 2, \ldots$ --- furthermore we can impose a relation on any number of variables of any sort. Formally, for every finite string of sorts (i.e.~every string in $\N^*$), we introduce a new relation symbol; in practice every constraint we will actually have will be defined uniformly for all possible sorts, so this will be simpler than it first seems.\footnote{The very attentive reader will have noticed that the resulting signature is \emph{infinite}, whereas our definitions formally are \emph{finite}. In principle this makes the model a bit more complicated, since the encoding of the relations/sorts now matters. This makes no trouble at all for us though: our goal here is to prove a hardness theorem --- and our reduction later on will happen to use only finitely many sorts and relation symbols. So one could take the finite subsignature corresponding to the part of the full signature we use, and show that even that simplified problem is hard. Furthermore for any arbitrary encoding of the sorts and relation symbols, our finite subsignature takes constant size, so this does not affect complexity.}


 Let us define the $\sigma$-structure $\poly$ as follows. We declare the interpretation of sort $x \in \N$ to be the set $\{ S \subseteq \N \mid r(S) \leq x \}$, i.e.~the set of schedules consistent with the frequency $x$. For every string of sorts $x_1, \ldots, x_n$ we define the constraint relation
\[
R^\poly_{x_1, \ldots, x_n}(S_1, \ldots, S_n) \coloneq \text{$S_1, \ldots, S_n$ are pairwise disjoint.}
\]
Note that this definition does not care about $x_1, \ldots, x_n$, so we just write $R^\poly$ with the understanding that every relation of every sort is defined uniformly.

\begin{observation}
    $\CSP_2(\poly)$ is exact poly scheduling.
\end{observation}

Now, let us define the approximate version. Define, for any $\alpha \in \mathbb{R}_{\geq 1}$, the $\sigma$-structure $\poly_\alpha$ as follows. The interpretation of sort $x$ is the set $\{ S \subseteq \N \mid r(S) \leq \alpha x \}$. The constraint relations are identical to $\poly$. Of course, $\poly_1 = \poly$.

\begin{observation}
    $\PCSP_2(\poly, \poly_\alpha)$ is $\alpha$-approximate poly scheduling.
\end{observation}

\paragraph{Gadgets.} Let us now attempt to create some gadgets for our problem. Our goal will be using the general hardness theorem above, with $S = 2$. Also, it looks strange to write $x \in 2$, so we will instead write $x : 2$ etc. Also all of our constraints are ``the same'', really we only have one constraint possible for every multiset of sorts, so we can omit the constraint label.

As explained in \Cref{thm:genericHardness}, our encoding and decoding maps (i.e.~$a_x$ and $h$) must be the same for all gadgets. So we define them now.

\begin{definition}
    Choose $N = 41$. Then let
    \begin{align*}
        a_x &= \{ t \in \mathbb{N} \mid t \equiv x \bmod 2 \}, \\
        h(S) &= S \cap \{1, \ldots, N \}.
    \end{align*}
    Note that $h$ takes at most $c = 2^{N}$ distinct values, which we identify with $\{1, \ldots, c\}$.
\end{definition}

\begin{definition}
    We define the gadget $\phi_{\NAE}(x : 2, y : 2, z : 2)$ as follows:
    \begin{center}
    \begin{tikzpicture}[yscale=-1]
        \node (x) at (0, 0){};
        \node (y) at (0, 2){};
        \node (z) at (0, 4){};
        
        \node[circle, draw] (C1) at (2,0){};
        \node[circle, draw] (C2) at (2,2){};
        \node[circle, draw] (C3) at (2,4){};
        \node[circle, draw] (C7) at (4,2){};

        \draw (x) -- (C1) node [midway, above] {$x : 2$};
        \draw (y) -- (C2) node [midway, above] {$y : 2$};
        \draw (z) -- (C3) node [midway, above] {$z : 2$};
        \draw (C7) -- (C1) node [midway, above] {$4$};
        \draw (C7) -- (C2) node [midway, above] {$4$};
        \draw (C7) -- (C3) node [midway, above] {$4$};
    \end{tikzpicture}
    \end{center}
\end{definition}

\begin{lemma}[Completeness]
    If $x, y, z \in \{1, 2 \}$ are not all equal, then $\phi_{\NAE}^\poly(a_x, a_y, a_z)$ is true.
\end{lemma}
\begin{proof}
    This is in general true, to see why we will explain the typical case $x = 2, y = 2, z = 1$. Then the following assignment explains why this is true. The edge label $an + b$ means the set of natural numbers congruent to $b$ modulo $a$.
    \begin{center}
    \begin{tikzpicture}[yscale=-1]
        \node (x) at (0, 0){};
        \node (y) at (0, 2){};
        \node (z) at (0, 4){};
        
        \node[circle, draw] (C1) at (2,0){};
        \node[circle, draw] (C2) at (2,2){};
        \node[circle, draw] (C3) at (2,4){};
        \node[circle, draw] (C7) at (4,2){};

        \draw (x) -- (C1) node [midway, above] {$2n$};
        \draw (y) -- (C2) node [midway, above] {$2n$};
        \draw (z) -- (C3) node [midway, above] {$2n + 1$};
        \draw (C7) -- (C1) node [midway, above right] {$4n + 1$};
        \draw (C7) -- (C2) node [midway, above] {$4n + 3$};
        \draw (C7) -- (C3) node [midway, below right] {$4n$};
    \end{tikzpicture}
    \end{center}
\end{proof}

\begin{lemma}[Soundness]
    For any $\alpha < \frac{3}{2}$ and $A, B, C \subseteq \mathbb{N}$ such that $\phi_{\NAE}^{\poly_\alpha}(A, B, C)$, we have that $h(A), h(B), h(C)$ are not all equal.
\end{lemma}
\begin{proof}
    We prove the contrapositive: suppose $h(A) = h(B) = h(C)$. Thus $A, B, C$ are all equal when projected to $\{1, \ldots, N\}$. Now consider the three sets $X, Y, Z$ that must label the three inner edges. We know $X, Y, Z$ have recurrence times at most 5 (they are integers $\leq 4 \alpha < 6$), and $A = B = C$ must have recurrence time at most 2 (it is an integer $\leq 2 \alpha < 3$).  So, as $N > 40$,
    \[
    \rho^N(X) + \rho^N(Y) + \rho^N(Z) + \rho^N(A) \geq \frac{3}{5} + \frac{1}{2} -\frac{4}{N} > 1.
    \]
    Hence $h(X), h(Y), h(Z), h(A) = h(B) = h(C)$ are not pairwise disjoint, and thus $\lnot \phi_{\NAE}^{\poly_\alpha}(A, B, C)$.
\end{proof}

\begin{definition}
    We define the gadget $\phi_{\equiv}(x : 2, y : 2, z : 2)$ as follows:
    \begin{center}
    \begin{tikzpicture}[yscale=-1]
        \node (x) at (0, 0){};
        \node (y) at (0, 2){};
        \node (z) at (0, 4){};
        
        \node[circle, draw] (C1) at (2,0){};
        \node[circle, draw] (C2) at (2,2){};
        \node[circle, draw] (C3) at (2,4){};
        \node[circle, draw] (C4) at (4,0){};
        \node[circle, draw] (C5) at (4,2){};
        \node[circle, draw] (C6) at (4,4){};

        \draw (x) -- (C1) node [midway, above] {$x : 2$};
        \draw (y) -- (C2) node [midway, above] {$y : 2$};
        \draw (z) -- (C3) node [midway, above] {$z : 2$};
        \draw (C1) -- (C4) node [midway, above] {$2$};
        \draw (C2) -- (C5) node [midway, above] {$2$};
        \draw (C3) -- (C6) node [midway, above] {$2$};
        \draw (C6) -- (C5) node [midway, right] {$4$};
        \draw (C4) -- (C5) node [midway, right] {$4$};
    \end{tikzpicture}
    \end{center}
\end{definition}

\begin{lemma}[Completeness]
    For any $x \in \{1, 2 \}$, we have that $\phi_{\equiv}^\poly(a_x, a_x, a_x)$ is true.
\end{lemma}
\begin{proof}
    Again we explain the typical case $x = 2$.
    \begin{center}
    \begin{tikzpicture}
        \node (x) at (0, 0){};
        \node (y) at (0, 2){};
        \node (z) at (0, 4){};
        
        \node[circle, draw] (C1) at (2,0){};
        \node[circle, draw] (C2) at (2,2){};
        \node[circle, draw] (C3) at (2,4){};
        \node[circle, draw] (C4) at (4,0){};
        \node[circle, draw] (C5) at (4,2){};
        \node[circle, draw] (C6) at (4,4){};

        \draw (x) -- (C1) node [midway, above] {$2n$};
        \draw (y) -- (C2) node [midway, above] {$2n$};
        \draw (z) -- (C3) node [midway, above] {$2n$};
        \draw (C1) -- (C4) node [midway, above] {$2n + 1$};
        \draw (C2) -- (C5) node [midway, above] {$2n + 1$};
        \draw (C3) -- (C6) node [midway, above] {$2n + 1$};
        \draw (C5) -- (C4) node [midway, right] {$4n$};
        \draw (C5) -- (C6) node [midway, right] {$4n + 2$};
    \end{tikzpicture}
    \end{center}
\end{proof}

\begin{lemma}[Soundness]
    For any $\alpha < \frac{3}{2}$ and $A, B, C \subseteq \mathbb{N}$ such that $\phi_{\equiv}^{\poly_\alpha}(A, B, C)$, we have that $h(A) =  h(B) =  h(C)$.
\end{lemma}
\begin{proof}
    Again, contrapositive:
    suppose without loss of generality that $h(A) \neq h(B)$.
     We now ignore completely the lower 3 vertices and the edges adjacent to them. For our choice of $\alpha$, note that the frequencies for the horizontal edges are still 2. Observe the left two edges are assigned the sets $2n$ and $2n + 1$. This means the middle edges are assigned $2n + 1$ and $2n$ respectively: the middle vertices enforce this odd--even structure! Hence the right edge must be the empty set, and thus $\lnot \phi_{\equiv}^{\poly_\alpha}(A, B, C)$.
\end{proof}

\begin{corollary}
    $\PCSP_2(\poly, \poly_\alpha)$ is \NP-hard for $\alpha < \frac{3}{2}$.
\end{corollary}
\begin{proof}
    The lemmas of this section, together with \Cref{thm:genericHardness}, imply that 
    our problem is \NP-hard via reduction from approximate 2 vs.~$2^{41} = \numprint{2199023255552}$ colouring of 3-uniform hypergraphs.
\end{proof}

\paragraph{Bipartite hardness.} Our proof easily extends to show that the problem remains \NP-hard even when the input instance is promised to be bipartite. Suppose we have some instance $I$ of $\PCSP_2(\poly, \poly_\alpha)$ that resulted from our reduction from $\PCSP((\NAE_2, {\equiv_2}), (\NAE_{2^{41}}, {\equiv_{2^{41}}}))$. The structure of $I$ is: one edge for every variable of the instance of $\PCSP_2((\NAE_2, {\equiv_2}), (\NAE_c, {\equiv_c}))$ we started with, plus many edges and vertices from all of the gadgets. Assign one of 2 colours to each vertex of $I$ such that this is a proper 2-colouring when restricted to the non-variable edges. (In other words, considering only edges within each gadget, we have a 2-colouring.) This is possible because each gadget, in isolation, is bipartite (even a tree).

Now, we intend to change our instance so that the semantics is the same, but it becomes bipartite, where the bipartition is given by this 2-colouring. This is very easy to do. Note that the only place where a bad edge could come from is a variable edge, say the edge for variable $v$. Now, replace this edge with a copy of $\phi_\equiv(x, y, z)$, identifying the two endpoints of $v$ with the edges for $x$ and $z$.
The soundness and completeness properties of $\phi_\equiv$ imply that this preserves the semantics of the reduction. This also makes the graph bipartite: the endpoints of $v$ are now linked by an even length path within $\phi_\equiv$.\footnote{Obviously it is possible to extend the 2-colouring to its vertices.}
Hence we deduce the following.


\begin{corollary}
    $\PCSP_2(\poly, \poly_\alpha)$ is \NP-hard for $\alpha < \frac{3}{2}$, even when the instance is promised to be bipartite.
\end{corollary}

\begin{footnotesize}\slshape
\paragraph{\slshape AI Disclosure.} 
Claude Fable 5.2 (Anthropic) was used for proofreading and proof reading (linguistic and logical correctness); the proof ideas are due to the authors.
Despite trying on several frontier models to improve the gadgets of our reduction, 
no better inapproximability ratio was found.
\par
\end{footnotesize}

{\small
\bibliographystyle{alphaurl}
\bibliography{bibliography}
}

\end{document}